\documentclass[aps,prl,reprint,superscriptaddress,amsmath,amssymb,raggedbottom]{revtex4-2}
\allowdisplaybreaks

\usepackage{graphicx}  % Include figure files
\usepackage{dcolumn}   % Align table columns on decimal point
\usepackage{bm}        % Bold math
\usepackage{hyperref}  % Hyperlinks
\usepackage{xr}        % Optional: cross-referencing if ever split
\usepackage{tikz}
\usetikzlibrary{arrows.meta,decorations.markings}

\newcommand{\be}{\begin{equation}} \newcommand{\ee}{\end{equation}}
\newcommand{\cN}{\mathcal{N}}
\newcommand{\cO}{\mathcal{O}}
\newcommand{\cF}{\mathcal{F}}
\newcommand{\cV}{\mathcal{V}}
\newcommand{\cZ}{\mathcal{Z}}
\newcommand{\bZ}{\mathbb{Z}}
\newcommand{\bC}{\mathbb{C}}
\newcommand{\bR}{\mathbb{R}}
\newcommand{\fn}{\mathfrak{n}}
\newcommand{\fg}{\mathfrak{g}}
\newcommand{\fm}{\mathfrak{m}}
\def\U{\mathrm{U}}
\def\SU{\mathrm{SU}}

\def\AdS{\mathrm{AdS}}
\def\CFT{\mathrm{CFT}}
\def\BPS{\mathrm{BPS}}
\def\BAE{\mathrm{BAE}}
\def\SE{\mathrm{SE}}
\def\nw{\mathrm{nw}}
\def\w{\mathrm{w}}
\DeclareMathOperator{\Tr}{Tr}

\DeclareMathOperator{\sgn}{sgn}
\DeclareMathOperator{\re}{\mathbb{R}e}

\DeclareMathOperator{\extr}{extr}

\hypersetup{
    colorlinks=true,
    linkcolor=blue,
    citecolor=blue,
    urlcolor=blue
}

\begin{document}

\title{A microscopic account for the entropy of baryonically charged black holes}

\author{Ziruo Zhang}
\email{zhangziruo@ucas.ac.cn}
\affiliation{University of the Chinese Academy of Sciences, Beijing 100190, China}

\date{\today}

\begin{abstract}
We resolve the long-standing puzzle that the large $N$ partition functions of holographic 3d superconformal field theories are seemingly independent of baryonic charges. In the topologically twisted index of the 3d $\cN = 2$ SCFT dual to M-theory on $\AdS_4\times Q^{1,1,1}/\bZ_k$, we identify a solution to the Bethe ansatz equations whose contribution exactly reproduces the entropy function of black holes with generic baryonic and mesonic charges. Crucially, two $\U(1)$ factors in the gauge group must be ungauged to admit the two baryonic symmetries of this theory. The resulting Bethe equations allows for solutions with two extra parameters, which are identified with K\"ahler parameters in the master volume of $Q^{1,1,1}/\bZ_k$. 
\end{abstract}

\maketitle

\textit{Introduction.}---One of the primary successes of the AdS/CFT correspondence is the account of the Bekenstein-Hawking entropy of supersymmetric (BPS) black holes in terms of the degeneracy of BPS states in the dual field theory. For static dyonically charged black holes in $\AdS_4\times\SE_7$ \cite{Cacciatori:2009iz,Donos:2012sy,Halmagyi:2013sla}, their boundary conditions \cite{Cabo-Bizet:2017xdr,Bobev:2020pjk} dictate that they contribute to the topologically twisted index (TTI) \cite{Benini:2015noa} of the dual 3d $\cN=2$ quiver guage theories, which can in turn be written as a sum over solutions to a set of Bethe asatz equations (BAEs). In this sum, the contribution of a particular Bethe solution exactly reproduces the black hole entropy function, whose Legendre transform gives the microcanonical entropy. This was first established in \cite{Benini:2015eyy,Benini:2016rke} for black holes in $\AdS_4\times S^7$, and later extended to more general Sasaki-Einstein manifolds $\SE_7$ in \cite{Hosseini:2016tor,Hosseini:2016ume}. However, there are two limitations to these computations. Firstly, the Bethe solution in \cite{Hosseini:2016tor,Hosseini:2016ume} is only valid for non-chiral quiver gauge theories, where every bifundamental chiral multiplet is paired with its conjugate. Recently, this limitation was overcome in \cite{Hosseini:2025jxb,Colombo:2026fgk} for the chiral quiver describing $\SE_7=Q^{1,1,1}/\bZ_k$. Secondly, the contribution of the Bethe solution was found to be independent of the fugacities and fluxes corresponding to baryonic symmetries \cite{Hosseini:2019ddy}. For context, the global symmetries of the dual field theory can be split into mesonic symmetries corresponding to the isometries of $\SE_7$, and baryonic symmetries arising from reducing the M-theory 3-form potential on non-trivial 2-cycles in $\SE_7$ \cite{Benishti:2010jn}. On the other hand, explicit black hole solutions carrying baryonic charges have been constructed in \cite{Halmagyi:2013sla}, and the uplift of their near-horizon geometries to 11-dimensional supergravity were found in \cite{Azzurli:2017kxo,Hong:2019wyi,Kim:2019umc,Kim:2020qec}. Even in theories where solutions have not yet been constructed, the putative black hole entropies can be computed with only topological data \cite{Couzens:2018wnk,Gauntlett:2019roi,Hosseini:2025ggq}. As such, a field theory computation which accounts for the entropy of baryonically charged black holes has thus far been missing. In the following, we will fill this gap for the specific case of black holes in $\AdS_4\times Q^{1,1,1}/\bZ_k$.

\begin{figure}[h!]
    \centering        
    
    \begin{tikzpicture}[
        gauge/.style={
            circle,
            draw=black,
            fill=white,
            minimum size=11mm,
            inner sep=0pt,
            thick
        },
        chiral/.style={
            thick,
            decoration={
                markings,
                mark=at position 0.5 with
                    {\arrow{Latex[length=3mm,width=2mm]}}
            },
            postaction={decorate}
        },
        doublechiral/.style={
            thick,
            decoration={
                markings,
                mark=at position 0.45 with
                    {\arrow{Latex[length=3mm,width=2mm]}},
                mark=at position 0.55 with
                    {\arrow{Latex[length=3mm,width=2mm]}}
            },
            postaction={decorate}
        }
    ]
    
    % Gauge nodes
    \node[gauge,label=left:$1$]  (1) at (-2,0) {$N_{+k}$};
    \node[gauge,label=right:$2$] (2) at ( 2,0) {$N_{+k}$};
    \node[gauge,label=above:$3$] (3) at (0, 2) {$N_{-k}$};
    \node[gauge,label=below:$4$] (4) at (0,-2) {$N_{-k}$};
    
    % B and C chirals
    \draw[chiral] (1) -- node[above left]  {$B_1$} (3);
    \draw[chiral] (2) -- node[above right] {$C_1$} (3);
    \draw[chiral] (4) -- node[below left]  {$C_2$} (1);
    \draw[chiral] (4) -- node[below right] {$B_2$} (2);
    
    % A chirals
    \draw[doublechiral] (3) --
        node[right=4pt] {$A_1,A_2$} (4);
    
    \end{tikzpicture}

    \caption{Quiver diagram of the 3d $\cN = 2$ theory dual to M-theory on $\AdS_4\times Q^{1,1,1}/\bZ_k$.}
    \label{fig: quiver}
    \end{figure}
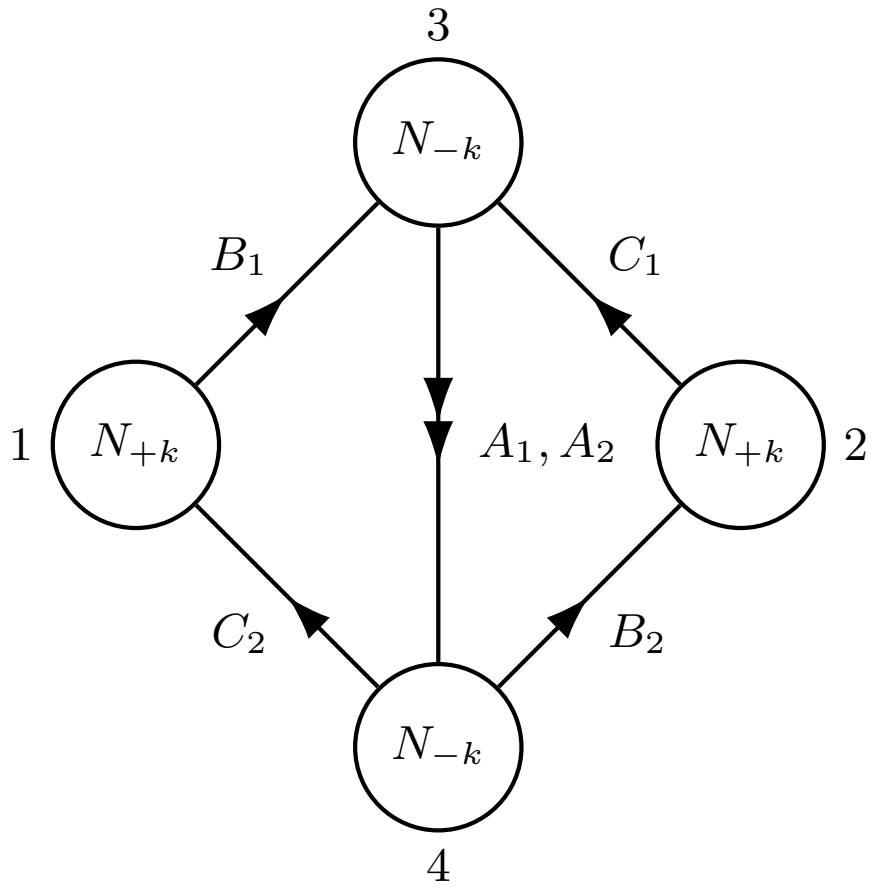

\textit{Setup.}---Following the conventions of \cite{Franco:2008um,Franco:2009sp}, M-theory on $\AdS_4\times Q^{1,1,1}/\bZ_k$ is dual to a 3d $\cN=2$ theory described by the 4-node chiral quiver in Figure \ref{fig: quiver}, where each node represents a $\U(N)$ factor in the gauge group. To be precise, not all of the diagonal $\U(1)$ subgroups of $\U(N)^4$ are gauged, but we shall postpone this subtlety to later. The nodes are indexed by $I=1,\ldots,4$, and the labels within the nodes indicate the rank of the gauge group, with subscripts specifying the Chern-Simons levels $k_I=(k,k,-k,-k)$ \footnote{If $k=1$, the Chern-Simons levels $k_I=(1,-1,0,0)$ and $(1,1,-1,-1)$ are both shown to give the cone over $Q^{1,1,1}$ as the moduli space of vacua \cite{Franco:2008um}, but we shall stick to $(k,k,-k,-k)$ since it uniformly applies for generic $k$, not just $k=1$.}. Each connecting arrow represents a bifundamental chiral multiplet transforming in the fundamental of the origin node and the antifundamental of the target node. The superpotential is
\be
W = \epsilon_{ij}\Tr(C_2B_1A_iB_2C_1A_j)\,,\quad i,j=1,2\,,
\ee
where $\epsilon$ is the antisymmetric tensor with $\epsilon_{12}=1$. 

\textit{Global symmetries and gauging.}---The $\U(1)_R$ charge assignments must satisfy the constraints \cite{Franco:2009sp}
\be
R(A_i)+R(B_1)+R(C_2) = 1\,,\quad R(A_i)+R(B_2)+R(C_1) = 1\,.
\ee
Apart from $\U(1)_R$, there is a manifest $\SU(2)_A$ flavour symmetry acting on the doublet $(A_1,A_2)$, with Cartan generator $M_A$, and an additional $\U(1)$ flavour symmetry $M$ assigning $M(B_1)=M(C_2)=1$, $M(B_2)=M(C_1)=-1$. One can then show that any other charge assignments under which $W$ has charge zero will necessarily be a generator of the diagonal $\U(1)$ subgroups in the $\U(N)$ gauge groups. Thus the fate of the remaining global symmetries rests on whether we choose to gauge the diagonal subgroups. This freedom is present in $\AdS_4/\CFT_3$ because an abelian gauge field in $\AdS_4$ admits Dirichlet boundary conditions on either the gauge field or its electromagnetic dual \cite{Witten:2003ya}. Choosing the former would source a conserved global $\U(1)$ current of the CFT, while the latter is equivalent to Neumann boundary conditions on the original gauge field, and thus the corresponding $\U(1)$ is gauged in the CFT. Let the diagonal gauge charges of the four nodes be $J_{I=1,\ldots,4}$, and define
\begin{eqnarray}
&J_+\equiv \frac{J_1-J_2}{2}\,,\quad J_-\equiv\frac{J_3-J_4}{2}\,,\\ 
&J_d\equiv\frac{1}{4}(J_1+J_2+J_3+J_4)\,,\quad J_k\equiv \frac{1}{4}(J_1+J_2-J_3-J_4)\,.\nonumber
\end{eqnarray}
To admit gauge invariant baryonic operators, we must only gauge $J_d$ and $J_k$ \cite{Benishti:2010jn,Rodriguez-Gomez:2011uua}. This is a crucial observation, which will have important ramifications when solving the Bethe equations. The global form of the gauge group is
\be\label{eq: global gauge grp}
\{(g_1,g_2,g_3,g_4)\in\mathrm{U}(N)^4:\det g_1=\det g_2,\det g_3 = \det g_4\}\,.
\ee
The ungauged $J_\pm$ generate two baryonic symmetries, which we parametrize by $K_B\equiv J_+-J_-$ and $K_C\equiv -J_+-J_-$. Naively, there seem to be two topological symmetries generated by $M_T \equiv *\frac{1}{2\pi}dA_d$ and $M_k\equiv *\frac{1}{2\pi}dA_k$, where $A_d$ and $A_k$ are the gauge fields conjugate to $J_d$ and $J_k$. However, since all of the chiral and vector multiplet fields are neutral under $J_d$, the only place that $A_d$ appears in the action is the Chern-Simons term $\propto k\int A_k\wedge dA_d$. Thus the equation of motion from varying $A_d$ is $M_k=0$. This holds in all correlation functions up to contact terms, and thus $M_k$ is not an additional conserved current of the CFT. Our enumeration of the global symmetries is now complete. There are mesonic symmetries $M_A$, $M$, $M_d$, and $R$, which correspond to the $\U(1)^4$ isometries of $Q^{1,1,1}/\bZ_k$, and two baryonic symmetries $K_B$, $K_C$ corresponding to $H_2(Q^{1,1,1}/\bZ_k) = H_5(Q^{1,1,1}/\bZ_k)=2$. The global charges of the chiral multiplets are listed in Table \ref{tab:charges}, where $R_0$ is an arbitrary reference R-symmetry. 

\begin{table}[h]
\caption{Charges of chiral
multiplets under the global symmetries and $J_k$.}
\centering
\renewcommand{\arraystretch}{1.3}
\begin{ruledtabular}
\begin{tabular}{@{\extracolsep{\fill}}c|cccccc}
 & $R_0$ & $M_A$ & $M$ & $M_d$
 & $K_B$ & $K_C$ \\
\hline
$A_1$ & $1$ & $1$ & $0$ & $0$ & $-1$ & $-1$ \\
$A_2$ & $1$ & $-1$ & $0$ & $0$ & $-1$ & $-1$ \\
\hline
$B_1$ & $0$ & $0$ & $1$ & $0$ & $1$ & $0$ \\
$B_2$ & $0$ & $0$ & $-1$ & $0$ & $1$ & $0$ \\
\hline
$C_1$ & $0$ & $0$ & $-1$ & $0$ & $0$ & $1$ \\
$C_2$ & $0$ & $0$ & $1$ & $0$ & $0$ & $1$ \\
\end{tabular}
\end{ruledtabular}
\label{tab:charges}
\end{table}

\textit{The index and its Bethe ansatz formula}---The topologically twisted index is defined as a partition function on $\Sigma_\fg\times S^1$, where $\Sigma_\fg$ is a genus $\fg$ Riemann surface \cite{Benini:2015noa,Benini:2016hjo}. A complex supercharge $Q$ is preserved by turning on a flux $\frac{1}{2\pi}\int_{\Sigma_\fg} F_R=\fg-1$ coupling to an R-charge $R$ with integer charge assignments. Without loss of generality, we can choose $R=R_0$. The index is then a trace over BPS states annihilated by $Q$ and its conjugate $Q^\dagger$:
\be
Z=\Tr_{\BPS}\left[(-1)^F y_A^{M_A}y^My_T^{M_T}z_B^{K_B}z_C^{K_C}\right]\,,
\ee
where $F$ is the fermion number, $y_A=e^{i\mu_A}$, $y=e^{i\mu}$, $y_T=e^{i\mu_T}$ are fugacities for the mesonic symmetries $M_A$, $M$, $M_T$ respectively, and $z_{B,C}=e^{i\beta_{B,C}}$ are fugacities for the baryonic symmetries $K_{B,C}$. The index also admits background magnetic fluxes on $\Sigma_\fg$ for the flavour symmetries. We denote the mesonic fluxes corresponding to $M_A$, $M$, $M_T$ by $m_A$, $m$, $m_T$ respectively, while the baryonic fluxes for $K_{B,C}$ are written as $b_{B,C}$. Supersymmetric localization then gives the index as a finite-dimensional countour integral over the gauge fugacities $u_{I,i}$ in each sector of gauge fluxes $\fm_{I,i}$: 
\begin{widetext}
\begin{eqnarray}
&Z=\frac{1}{(N!)^4}\sum_{\fm_I\in\bZ^N}\delta_{\sum_i(\fm_{1,i}-\fm_{2,i}),0}\delta_{\sum_i(\fm_{3,i}-\fm_{4,i}),0}\oint_{\text{JK}}\prod_{I,i}\frac{dx_{I,i}}{2\pi ix_{I,i}}\delta\left(\prod_i x_{1,i}-\prod_i x_{2,i}\right)\delta\left(\prod_i x_{3,i}-\prod_i x_{4,i}\right)\nonumber\\
&\left(\det P^THP\right)^\fg\prod_{I,i}\left(x_{I,i}^{k_I\fm_{I,i}}x_{I,i}^{\frac{1}{4}m_T}y_T^{\frac{1}{4}\fm_{I,i}}\right)\prod_{I=1}^4\prod_{\substack{i,j=1\\i\neq j}}^N\left(1-\frac{x_{I,i}}{x_{I,j}}\right)^{1-\fg}\nonumber\\
&\prod_{i,j=1}^N\left[\hat{a}\left(x_{3,i}x_{4,j}^{-1}y_Az_A\right)^{\fm_{3,i}-\fm_{4,j}+m_A+b_A+1-\fg}\hat{a}\left(x_{3,i}x_{4,j}^{-1}y_A^{-1}z_A\right)^{\fm_{3,i}-\fm_{4,j}-m_A+b_A+1-\fg}\right.\\
&\hat{a}\left(x_{1,i}x_{3,j}^{-1}yz_B\right)^{\fm_{1,i}-\fm_{3,j}+m+b_B+1-\fg}\hat{a}\left(x_{4,i}x_{2,j}^{-1}y^{-1}z_B\right)^{\fm_{4,i}-\fm_{2,j}-m+b_B+1-\fg}\nonumber\\
&\left.\hat{a}\left(x_{2,i}x_{3,j}^{-1}y^{-1}z_C\right)^{\fm_{2,i}-\fm_{3,j}-m+b_C+1-\fg}\hat{a}\left(x_{4,i}x_{1,j}^{-1}yz_C\right)^{\fm_{4,i}-\fm_{1,j}+m+b_C+1-\fg}\right]\,,\nonumber
\end{eqnarray}
\end{widetext}
where JK stands for the Jeffrey-Kirwan residue \cite{Benini:2015noa,Benini:2016hjo,Benini:2013nda}, and we defined the auxiliary variables $z_A\equiv z_B^{-1}z_C^{-1}=e^{i\beta_A}$, $\beta_A\equiv-\beta_B-\beta_C$, $b_A\equiv\fg-1-b_B-b_C$, along with $\hat{a}(x)\equiv (x^{-\frac{1}{2}}-x^{\frac{1}{2}})^{-1}$. The matrix $P^THP$ can be found in \eqref{eq: Q operators}. The constraints $\prod_ix_{1,i}=\prod_ix_{2,i}$, $\prod_ix_{3,i}=\prod_ix_{4,i}$ come from the gauging \eqref{eq: global gauge grp}, and the corresponding GNO quantization conditions \cite{Goddard:1976qe} imply the restrictions $\sum_i(\fm_{1,i}-\fm_{2,i})=\sum_i(\fm_{3,i}-\fm_{4,i})=0$ on the gauge fluxes. We solve this flux constraint by taking $\fm_{I,i=1,\ldots,N-1}$, $\fm_\pm$ as free variables and parametrizing $\fm_{I=1,2,N}=\fm_+ -\sum_{i=1}^{N-1}\fm_{I=1,2,i}$, $\fm_{I=3,4,N}=\fm_- -\sum_{i=1}^{N-1}\fm_{I=3,4,i}$. Generically, the JK residue only receives contributions from a bounded set of gauge fluxes \cite{Benini:2016hjo,Closset:2016arn}, and one can formally perform the sums over $\fm_{I,i=1,\ldots,N-1}$ and $\fm_\pm$ as geometric series to obtain
\begin{widetext}
\begin{eqnarray}
&Z=\sum_{\{x_{I,i}\}\in\BAE\;\mathrm{sols}}\left(\det P^THP\right)^{\fg-1}\prod_{I,i}\left(x_{I,i}^{\frac{1}{4}m_T}\right)\prod_{I=1}^4\prod_{\substack{i,j=1\\i\neq j}}^N\left(1-\frac{x_{I,i}}{x_{I,j}}\right)^{1-\fg}\prod_{i,j=1}^N\left[\hat{a}\left(x_{3,i}x_{4,j}^{-1}y_Az_A\right)^{m_A+b_A+1-\fg}\right.\nonumber\\
&\hat{a}\left(x_{3,i}x_{4,j}^{-1}y_A^{-1}z_A\right)^{-m_A+b_A+1-\fg}\hat{a}\left(x_{1,i}x_{3,j}^{-1}yz_B\right)^{m+b_B+1-\fg}\hat{a}\left(x_{4,i}x_{2,j}^{-1}y^{-1}z_B\right)^{-m+b_B+1-\fg}\hat{a}\left(x_{2,i}x_{3,j}^{-1}y^{-1}z_C\right)^{-m+b_C+1-\fg}\nonumber\\
&\left.\hat{a}\left(x_{4,i}x_{1,j}^{-1}yz_C\right)^{m+b_C+1-\fg}\right]\,.\label{eq: BA formula}
\end{eqnarray}
The sum runs over solutions to the Bethe ansatz equations (BAEs) $Q_{I,i}/Q_{I,N}=Q_{1,N}Q_{2,N}=Q_{3,N}Q_{4,N}=1$, where 
\begin{eqnarray}\label{eq: Q operators}
&Q_{1,i}\equiv y_T^\frac{1}{4}x_{1,i}^k\prod_{j=1}^N\frac{\hat{a}(yz_Bx_{1,i}x_{3,j}^{-1})}{\hat{a}(yz_Cx_{4,j}x_{1,i}^{-1})}\,,\quad Q_{2,i}\equiv y_T^{\frac{1}{4}}x_{2,i}^k\prod_{j=1}^N\frac{\hat{a}(y^{-1}z_Cx_{2,i}x_{3,j}^{-1})}{\hat{a}(y^{-1}z_Bx_{4,j}x_{2,i}^{-1})}\,,\nonumber\\
&Q_{3,i}\equiv y_T^\frac{1}{4}x_{3,i}^{-k}\prod_{j=1}^N\frac{\hat{a}(y_Az_Ax_{3,i}x_{4,j}^{-1})\hat{a}(y_A^{-1}z_Ax_{3,i}x_{4,j}^{-1})}{\hat{a}(yz_Bx_{1,j}x_{3,i}^{-1})\hat{a}(y^{-1}z_Cx_{2,j}x_{3,i}^{-1})}\,,\quad Q_{4,i}=y_T^\frac{1}{4}x_{4,i}^{-k}\prod_{j=1}^N\frac{\hat{a}(y^{-1}z_Bx_{4,i}x_{2,j}^{-1})\hat{a}(yz_Cx_{4,i}x_{1,j}^{-1})}{\hat{a}(y_Az_Ax_{3,j}x_{4,i}^{-1})\hat{a}(y_A^{-1}z_Ax_{3,j}x_{4,i}^{-1})}\,\\
&p_{I,i}\equiv e_{I,i}-e_{I,N}\,,\;p_+\equiv e_{1,N}+e_{2,N}\,,\;p_-\equiv e_{3,N}+e_{4,N}\,,\quad P\equiv (p_{I,i}\,;\,p_+\,;\,p_-)\,,\quad H_{Ii,Jj}\equiv x_{J,j}\frac{\partial\log Q_{I,i}}{\partial x_{J,j}}\,.\nonumber
\end{eqnarray}
$e_{I,i}$ are standard basis vectors of $\bC^{4N}$, which makes $P$ a $4N\times (4N-2)$ matrix.
\end{widetext}
The unknowns are the gauge fugacities $x_{I,i}=e^{iu_{I,i}}$, or more conveniently, the gauge holonomies $u_{I,i}$, which must satisfy the constraints $\sum_i(u_{1,i}-u_{2,i})=2\pi m_+$, $\sum_i(u_{4,i}-u_{3,i})=2\pi m_-$ for $m_\pm\in\bZ$. The summand in \eqref{eq: BA formula} is then evaluated on each solution. Equivalently, the BAEs can be written as
\be
Q_{1,i}=L_+\,,\quad Q_{2,i}=L_+^{-1}\,,\quad Q_{3,i}=L_-\,,\quad Q_{4,i}=L_-^{-1}\,,
\ee
where $L_\pm\in\bC$. If we had gauged all of the diagonal subgroups $\U(1)^4\subset\U(N)^4$, the resulting BAEs would have had $L_\pm = 1$. As we shall see, the solutions whose contributions carry a nontrivial dependence on baryonic chemical potentials and fluxes are precisely those with $L_\pm \neq 1$.

\begin{figure*}[htbp]
  \centering
  % Row 1: Densities
  \raisebox{-1.5pt}{\includegraphics[width=0.35\textwidth]{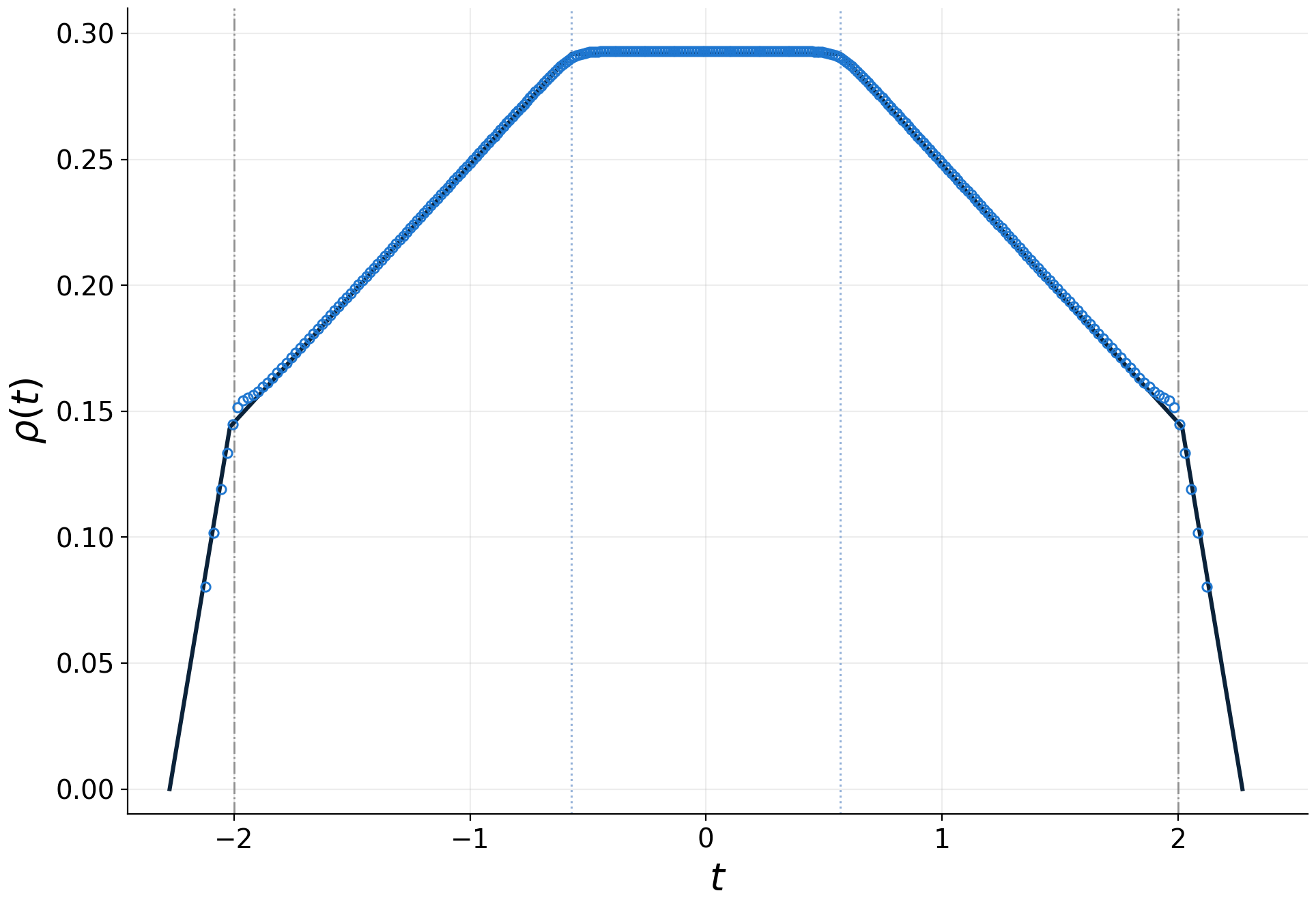}}%
  \hfill
  \includegraphics[width=0.63\textwidth]{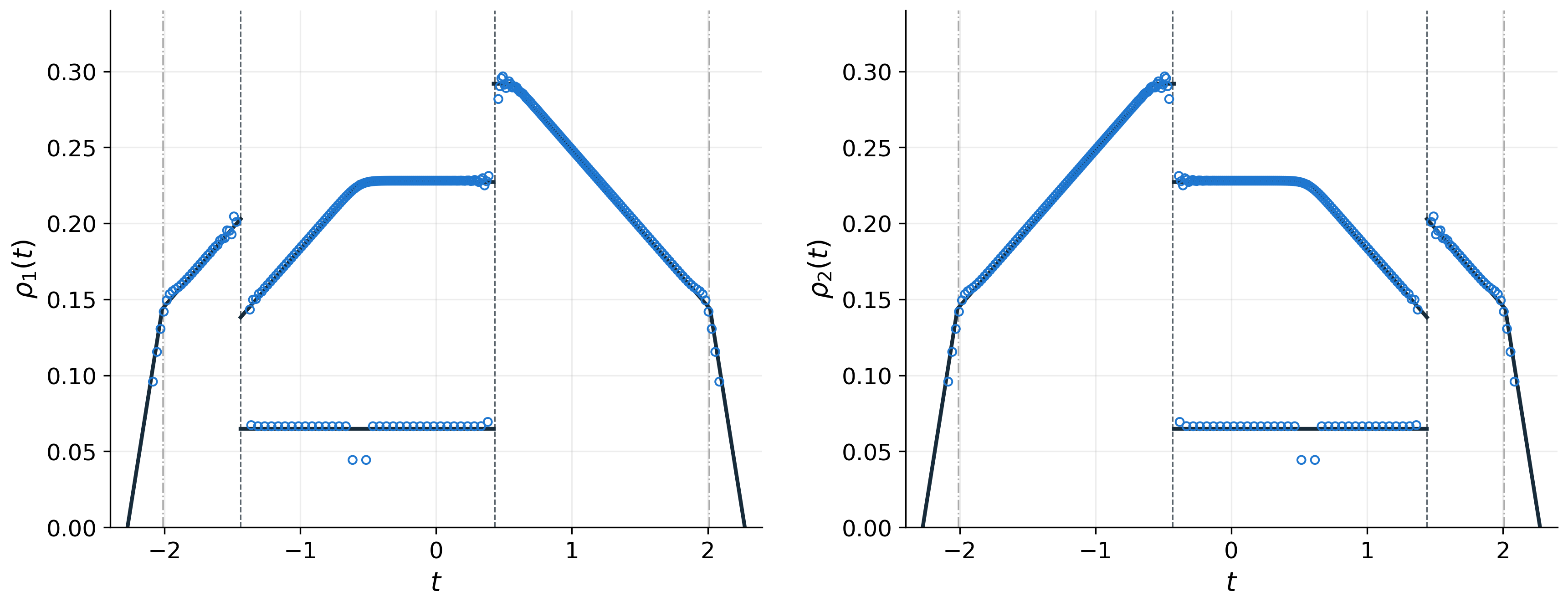}

  \vspace{4pt} % Tight vertical gap between rows

  % Row 2: Phases
  \raisebox{-0.5pt}{\includegraphics[width=0.35\textwidth]{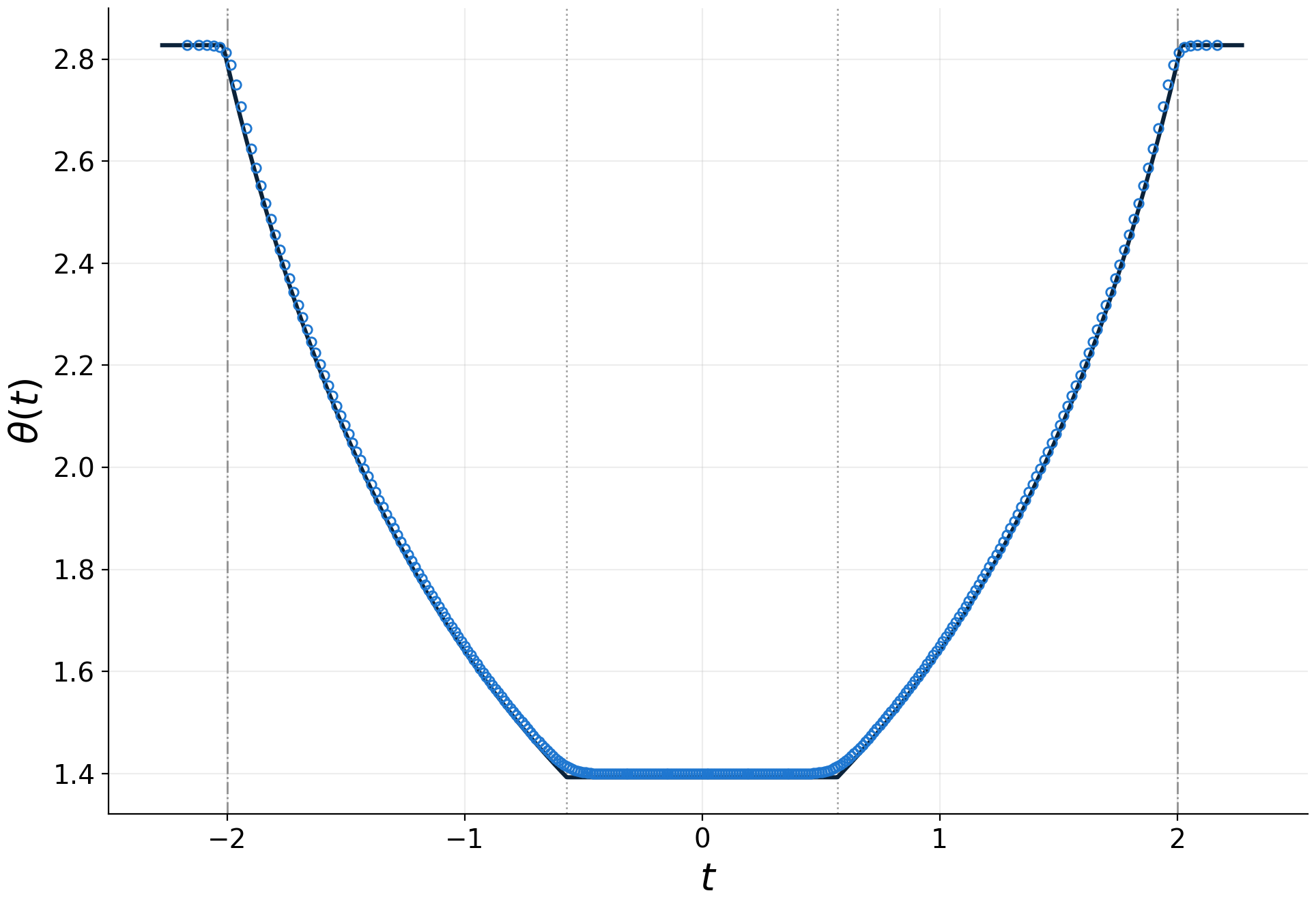}}%
  \hfill
  \includegraphics[width=0.63\textwidth]{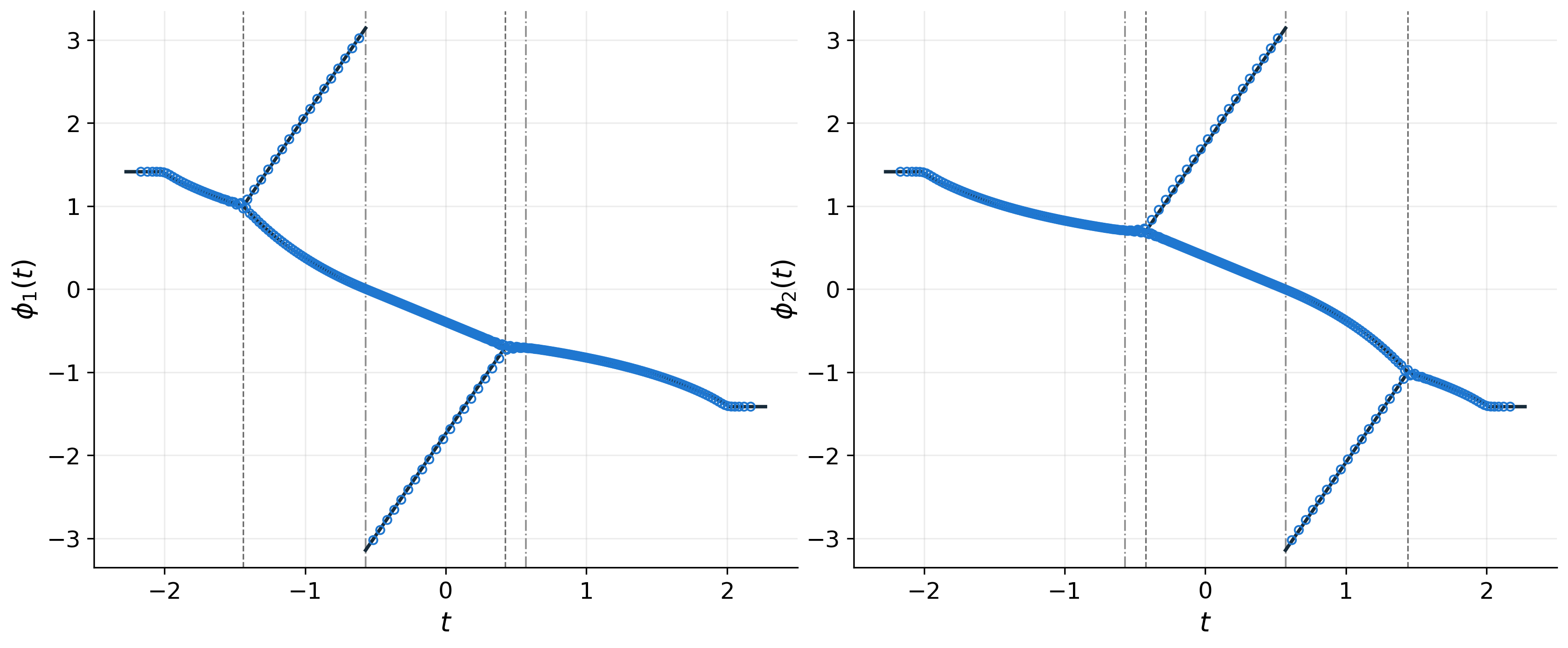}

  \caption{Plots of the densities $\rho(t)$, $\rho_r(t)$ in the first row, and phases $\theta(t)$, $\phi_r(t)$ in the second row. In each panel, the numerical data are plotted using blue circles, while the analytic large $N$ solution is plotted with a solid black line.}
  \label{fig: num sol comparison}
\end{figure*}

\textit{The Bethe solution}---Our search for a solution began numerically. Mimicking the distribution of gauge holonomies in  \cite{Hosseini:2025jxb}, we were lucky to find a reliable seed solution at $N=10$, which was then extended to large $N$ in steps using the same method as \cite{Hosseini:2025jxb}. Namely, an initial guess for the solution at $N+1$ is obtained by scaling the imaginary parts of the gauge holonomies as $\sqrt{N}$, and interpolating their real parts. The Levenberg-Marquardt algorithm was then applied to the guess until residual errors in the Bethe equations were sufficiently small. We had assistance from GPT-6 when implementing this numerical scheme. Motivated by the numerical solution, we then searched for an analytic large $N$ solution with the ansatz
\begin{eqnarray}
    &u_{r,i}=i\sqrt{N}t_{r,i}+R+\epsilon_r\frac{\beta_C-\beta_B}{2}+\phi_r(t_{r,i})\,,\nonumber\\
    &\quad r=1,2\,,\quad \epsilon_r=\begin{cases}+1\,, & r = 1\\ -1\,, & r=2\end{cases}\label{eq: u ansatz}\\
    &u_{3,i}=i\sqrt{N}t_i+R-\frac{\theta(t_i)+\beta_A}{2}\,,\nonumber\\ &u_{4,i}=i\sqrt{N}t_i+R+\frac{\theta(t_i)+\beta_A}{2}\,.\nonumber
\end{eqnarray}
Here, $R\in\bR$ is a common phase that cannot be determined by the BAEs at leading order in $N$. It also disappears from the leading $\cO(N^{3/2})$ coefficient of $\log Z$. We choose the branch $\phi_r\in (-\pi,\pi]$, and assume that 
\be\label{eq: theta range assump}
\mu_A\in [0,2\pi)\,,\quad 2|\mu| < \theta(t) < \pi -|\mu_A-\pi|\,,
\ee
which must be checked posteriori once the solution for $\theta(t)$ is found. At large $N$, the distributions of imaginary parts are described by the densities
\begin{eqnarray}
&\rho(t)\equiv\lim_{N\rightarrow\infty}\frac{1}{N}\sum_i\delta(t-t_i)\,,\nonumber\\
&\rho_r(t)\equiv\lim_{N\rightarrow\infty}\frac{1}{N}\sum_i\delta(t-t_{r,i})\,.
\end{eqnarray}  
Let $\Lambda_\pm\equiv \pm\frac{\log|L_\pm|}{\sqrt{N}}=\cO(1)$. Plugging the ansatz \eqref{eq: u ansatz} into the BAEs and taking the continuum limit, we obtain a solution with three parameters: $\Lambda_\pm$ and an integration constant $\Lambda_0$. The detailed derivation can be found in the Supplemental Material~\cite{SupplementalMaterial}. Defining
\begin{eqnarray}
    &f_\pm(t) \equiv \frac{|kt+\Lambda_+|\pm|kt-\Lambda_+|}{2}\,,\quad \alpha\equiv 4\mu^2-\mu_A^2+2\pi\mu_A\,,\nonumber\\ 
    &\theta_\pm\equiv \pi\pm|\mu_A-\pi|\,,\\
    &t_{s_1,s_2}\equiv s_1\frac{\Lambda_0+\theta_{s_2}\Lambda_- - 2s_1\mu\Lambda_+}{k\theta_{s_2} - s_1\mu_T}\,,\quad s_{1,2}=\pm 1\,,\nonumber
\end{eqnarray}
the density and phases for the holonomies of nodes 3 and 4 are given by
\begin{equation}\label{eq: node 3 4 sol}
\left\{
\begin{aligned}
  &\text{For } t_{-,+} < t < t_{+,+}: \\
  &\quad \rho(t) = \frac{2\pi(\mu_T t - 2\mu f_-(t) + \Lambda_0) + \alpha(\Lambda_- - f_+(t))}{\alpha^2 - 16\pi^2\mu^2} \,, \\
  &\quad \rho(t)\theta(t) = \frac{\alpha(\mu_T t - 2\mu f_-(t) + \Lambda_0) + 8\pi\mu^2(\Lambda_- - f_+(t))}{\alpha^2 - 16\pi^2\mu^2} \,, \\[0.8em]
  &\text{For } t_{-,-} < t < t_{-,+} \;\;\text{or}\;\; t_{+,+} < t < t_{+,-}: \\
  &\quad \rho(t) = \frac{\mu_T t - 2\mu f_-(t) + \Lambda_0 + \theta_-(\Lambda_- - f_+(t))}{2|\mu_A - \pi|(\theta_-^2 - 4\mu^2)} \,, \\
  &\quad \theta(t) = \theta_- - e^{-\sqrt{N}Y(t)} \,, \\
  &\quad Y(t) = f_+(t) - \Lambda_- - (\theta_-^2 - 4\mu^2)\rho(t) \,.
\end{aligned}
\right.
\end{equation}
We assume that $\Lambda_+>0$ and $t_{-,+}<-\frac{\Lambda_+}{k}<\frac{\Lambda_+}{k}<t_{+,+}$. In this case, $\rho$ and $\theta$ have two other kinks at $t=\pm\frac{\Lambda_+}{k}$ within the region $t\in (t_{-,+},t_{+,+})$. To conveniently describe the solution for the holonomies of nodes 1 and 2, we define
\be
\gamma_r(t)\equiv\frac{\theta(t)}{2}+\epsilon_r\mu\,,\quad T_r(t)\equiv 2\rho(t)\gamma_r(t)(\pi-\gamma_r(t))\,.
\ee
Note that due to \eqref{eq: theta range assump}, $\gamma_r(t)\in (0,\pi)$ and $T_r(t)>0$. In the region $|kt+\epsilon_r\Lambda_+|<T_r(t)$, the holonomies split into two curves in the complex plane described by $\phi_r^{\nw}(t)$ and $\phi_r^{\w}(t)$, with corresponding densities $\rho_r^{\nw}(t)$ and $\rho_r^{\w}(t)$ summing to $\rho(t)$. As $kt+\epsilon_r\Lambda_+$ ranges from $-T_r$ to $T_r$, we define the winding number of the curve as the number of times $\phi_r(t)$ crosses the branch cut at $\pm\pi$. By this measure, $\phi_r^\mathrm{nw}$ and $\phi_r^\mathrm{w}$ have winding numbers $0$ and $1$, hence the labels ``nw'' and ``w'' for non-winding and winding respectively. In the complement region $|kt+\epsilon_r\Lambda_+|>T_r(t)$, the holonomies lie on a single curve. The explicit solution is  
\begin{equation}\label{eq: node 1 2 sol}
\left\{
\begin{aligned}
  &\text{For } |kt+\epsilon_r\Lambda_+| < T_r(t): \\
  &\quad \phi_r(t)=\begin{cases}
        -\frac{kt+\epsilon_r\Lambda_+}{2\rho(t)\left(\pi-\gamma_r(t)\right)}\equiv \phi_r^\mathrm{nw}(t)\,,\\
        \frac{kt+\epsilon_r\Lambda_+}{2\rho(t)\gamma_r(t)}-\sgn(kt+\epsilon_r\Lambda_+)\pi\equiv \phi_r^\mathrm{w}(t)\,,
    \end{cases}\\
    &\quad \rho(t) = \rho^\mathrm{nw}_r(t)+\rho^\mathrm{w}_r(t)\,, \quad \begin{cases}\rho^\mathrm{nw}_r(t) = \left(1-\frac{\gamma_r(t)}{\pi}\right)\rho(t)\,, \\
    \rho^\mathrm{w}_r(t) = \frac{\gamma_r(t)}{\pi}\rho(t)\,.
    \end{cases}\\[0.8em]
  &\text{For } |kt+\epsilon_r\Lambda_+| > T_r(t): \\
  &\quad \phi_r(t) = -\sgn(kt+\epsilon_r\Lambda_+)\gamma_r(t)+e^{-\sqrt{N}Y_r(t)}\,,\\
  &\quad \rho_r(t) = \rho(t)\,,\quad Y_r(t) = |kt+\epsilon_r\Lambda_+|-T_r(t)\,.
\end{aligned}
\right.
\end{equation}
Since $T_r(t)$ is at most quadratic in $t$, the locations of the transition points between regions at $|kt+\epsilon_r\Lambda_+|=T_r(t)$ can be easily determined. Like in \eqref{eq: node 3 4 sol}, the limits of $t$ are at $t_{-,-}$ and $t_{+,-}$, where $\rho = 0$. With \eqref{eq: node 1 2 sol} and \eqref{eq: node 3 4 sol}, the full solution is determined, except for $\Lambda_\pm$ and $\Lambda_0$. They are fixed by the three constraints that the density is normalized to $1$, $\sum_i(u_{1,i}-u_{2,i})=2\pi m_+$, and $\sum_i(u_{4,i}-u_{3,i})=2\pi m_-$. Let $m_{\pm,N}\equiv m_\pm/N$. In the large $N$ limit, the constraints are
\begin{eqnarray}\label{eq: constr fixing Lambda}
    &\int_{t_{-,-}}^{t_{+,-}} dt\rho(t) = 1\,,\quad\int_{t_{-,-}}^{t_{+,-}} dt\rho(t)\theta(t) = 2\pi m_{-,N}-\beta_A\,,\nonumber\\
    &\int_{-\frac{\Lambda_+}{k}}^{\frac{\Lambda_+}{k}}dt\rho(t)\theta(t)+2\mu\left(\int_{\frac{\Lambda_+}{k}}^{t_{+,-}}dt\rho(t)-\int_{t_{-,-}}^{-\frac{\Lambda_+}{k}}dt\rho(t)\right)\nonumber\\
    &=\beta_C-\beta_B-2\pi m_{+,N}\,.
\end{eqnarray}
We are unable to fix $m_{\pm,N}$ using the BAEs, but numerical tests seem to indicate that the solution is only realised with $m_{-,N}=1/3$ and $m_{+,N}=0$ for the values of chemical potentials that we examined. We shall assume these values in the following. In Figure \ref{fig: num sol comparison}, we compare this analytic solution in the large $N$ limit with the numerical solution at $\mu=\mu_T=0$, $\mu_A=\frac{11\pi}{10}$, $\beta_A=\frac{67\pi}{600}$, $\beta_B=-\frac{311\pi}{2400}$, $\beta_C=\frac{43\pi}{2400}$, $N=302$ \footnote{For these values, \eqref{eq: constr fixing Lambda} fixes $(\Lambda_+,\Lambda_-,\Lambda_0)=(\frac{59\pi}{800\kappa},\frac{111\pi}{400\kappa}-\pi\kappa,\frac{99\pi^2\kappa}{100})$, where $\kappa = \sqrt{\frac{1740-7\sqrt{60853}}{80}}$}. The numerical densities are defined via finite differences $\rho(t_i)=2/(N(t_{i+1}-t_{i-1}))$, $\theta(t_i)$ is computed as $\re(u_{4,i}-u_{3,i})-\beta_A$, and $\phi_r(t_i)$ are extracted using the fitted value $R=0$. The analytic large $N$ solution (solid black line) closely matches the numerical data (blue circles) \footnote{In the case where $\U(N)^4$ is gauged, and $\Lambda_\pm = 0$, one can check that our solution agrees with the solution found in \cite{Colombo:2026fgk}. However, we also provide an analytic prediction for the ``bulk region'' $|kt+\epsilon_r\Lambda_+|<T_r(t)$ in \eqref{eq: node 1 2 sol}.}. 

\textit{The gravitational block}---To match the solution's contribution to $\log Z$ with the black hole entropy function, the key observation is that the extremization equations in the Legendre transform used to compute the gravitational block $\cF$ \cite{Hosseini:2019iad} are identical to the constraints \eqref{eq: constr fixing Lambda}, where $(\Lambda_0,\Lambda_\pm)$ play the role of the K\"ahler parameters that are eliminated in favour of the chemical potentials. In the following, we establish this match. On one hand, it is straightforward to check that the constraints \eqref{eq: constr fixing Lambda} can be derived from extremizing
\begin{eqnarray}
    &\Lambda_0+\beta_+\Lambda_+ +\beta_-\Lambda_--\Omega\,,\quad\beta_+\equiv \beta_B-\beta_C\,,\\
    &\beta_-\equiv\frac{2\pi}{3}-\beta_A\,,\quad \Omega\equiv\int dt\rho(t)^2\left(\alpha\theta(t)-\pi\theta(t)^2-4\pi\mu^2\right)\,.\nonumber
\end{eqnarray}
with respect to $(\Lambda_0,\Lambda_\pm)$. On the other hand, using the conventions of \cite{Hosseini:2025ggq,Hosseini:2025mgf}, the master volume $\cV$ of $Q^{1,1,1}/\bZ_k$ is originally a function of 6 K\"ahler parameters $\lambda_{a=1,\ldots,6}$ and 4 equivariant parameters $b_{i=1,\ldots,4}$. For black holes, supersymmetry fixes $b_1 = 1$ \cite{Hosseini:2019ddy,Gauntlett:2019roi}. The gravitational block or free energy $\cF$ is then defined as the Legendre transform of $\cV$ with respect to $\lambda_a$, where the conjugate variables are the chemical potentials $\Delta_a$. Specifically,
\be\label{eq: LT def}
\cF(\Delta_a)=32\pi^3\extr_{\lambda_a}\left[-\frac{N}{2}\sum_{a=1}^6\Delta_a\lambda_a-\cV(\lambda_a,b_i)\right]\,,
\ee
where $\extr_{\lambda_a}f$ means solving the extremization equations of $f$ with respect to $\lambda_a$ and evaluating $f$ on the stationary points \footnote{The overall normalization of \eqref{eq: LT def} comes from equation (10) of \cite{Hosseini:2025ggq}.}. Importantly, $\cV$ is invariant under a 3-dimensional set of gauge transformations on $\lambda_a$. This gives 3 constraints on the 6 extremization equations, which allows us to eliminate the 3 remaining equivariant parameters $b_{1,2,3}$ in terms of $\Delta_a$:
\begin{eqnarray}\label{eq: elim b_i}
&b_2=\frac{1}{2}(\Delta_1+\Delta_4+\Delta_5)\,,\quad b_3=\frac{1}{2}(\Delta_2+\Delta_5+\Delta_6)\,,\nonumber\\
&b_4 = \frac{1}{2}(\Delta_3+\Delta_4+\Delta_6)\,.
\end{eqnarray}
After substituting $b_{2,3,4}(\Delta_a)$ into \eqref{eq: LT def}, the entire function to be extremized is identically invariant under gauge transformations of $\lambda_a$. Choosing the gauge $\lambda_1=\lambda_2=\lambda_3=0$, the Legendre transform then becomes
\be\label{eq: free energy defn}
\cF(\Delta_a)=32\pi^3\extr_{\lambda_{4,5,6}}\left[-\frac{N}{2}\sum_{a=4}^6\Delta_a\lambda_a-\cV(\lambda_{4,5,6},b_i(\Delta_a))\right]\,.
\ee
Due to a quotient in the angular integration domain, the master volume of $Q^{1,1,1}/\bZ_k$ is simply $1/k$ times the master volume of $Q^{1,1,1}$, where the latter is given in (3.45) of \cite{Hosseini:2025mgf}. Substituting \eqref{eq: elim b_i}, the gauge choice, and the dictionary
\begin{eqnarray}\label{eq: chem pot lambda dict}
    &\pi\Delta_1=\beta_A+\mu_A-\frac{2\pi}{3}\,,\quad \pi\Delta_2=\beta_B+\mu-\frac{\mu_T}{2k}+\frac{\pi}{3}\,,\nonumber\\
    &\pi\Delta_3=\beta_C-\mu-\frac{\mu_T}{2k}+\frac{\pi}{3}\,,\quad \pi\Delta_4=\beta_B-\mu+\frac{\mu_T}{2k}+\frac{\pi}{3}\,,\nonumber\\
    &\pi\Delta_5=\beta_C+\mu+\frac{\mu_T}{2k}+\frac{\pi}{3}\,,\quad \pi\Delta_6=\beta_A-\mu_A+\frac{4\pi}{3}\,,\nonumber\\
    &\lambda_4=-\frac{\sqrt{N}}{8\pi^3}\left(\frac{\Lambda_0+(2\pi-\mu_A)\Lambda_-+2\mu\Lambda_+}{2\pi-\mu_A+\frac{\mu_T}{k}}+\Lambda_+\right)\,,\\
    &\lambda_5=-\frac{\sqrt{N}}{8\pi^3}\left(\frac{\Lambda_0+(2\pi-\mu_A)\Lambda_-+2\mu\Lambda_+}{2\pi-\mu_A+\frac{\mu_T}{k}}-\Lambda_+\right)\,,\nonumber\\
    &\lambda_6=-\frac{\sqrt{N}}{8\pi^3}\frac{\Lambda_0-\frac{\mu_T}{k}\Lambda_-+2\mu\Lambda_+}{2\pi-\mu_A+\frac{\mu_T}{k}}\,,\nonumber
\end{eqnarray}
into the master volume, we find that \footnote{Note that $\sum_{a=1}^6\Delta_a=2$, which is consistent with the conventions of \cite{Hosseini:2025mgf}.}
\begin{eqnarray}\label{eq: equality of functionals}
&-\frac{N}{2}\sum_{a=4}^6\Delta_a\lambda_a-\cV(\lambda_{4,5,6},b_i(\Delta_a))\nonumber\\
&=\frac{N^\frac{3}{2}}{16\pi^4}\left(\Lambda_0+\beta_+\Lambda_++\beta_-\Lambda_--\Omega\right)\,.
\end{eqnarray}
Thus, $(\Lambda_\pm,\Lambda_0)$ can be precisely identified with the K\"ahler parameters $\lambda_{4,5,6}$ via \eqref{eq: chem pot lambda dict} because they solve the same extremization problem. The dictionary in \eqref{eq: chem pot lambda dict} is deduced by first identifying vectors $v^a$ of the toric fan with the chiral multiplets $A_i$, $B_i$, $C_i$ through comparing the GLSM charges in \cite{Benishti:2010jn} with the baryonic charge assignments in \cite{Hosseini:2025mgf}. The chemical potential corresponding to each chiral can then be fixed by considering the global charges of gauge invariant monomial operators in $A_i$, $B_i$, $C_i$. The chemical potential for the topological symmetry enters because gauge invariance requires a generic polynomial to be dressed by chiral monopole operators $e^\Phi$, where $\Phi$ is the chiral resulting from dualizing the vector multiplet containing $A_d$ \cite{deBoer:1997kr,Aharony:1997bx}. \eqref{eq: free energy defn} and \eqref{eq: equality of functionals} then imply that
\begin{eqnarray}\label{eq: F normalized}
F(\Delta_a)\equiv\frac{\cF(\Delta_a)}{N^\frac{3}{2}}=\frac{2}{\pi}\left[\Lambda_0+\beta_+\Lambda_++\beta_-\Lambda_- -\Omega\right]\,,
\end{eqnarray}
where the K\"ahler parameters are evaluated at their extremal values. Since $\Omega$ is a homogeneous cubic polynomial in $(\Lambda_\pm,\Lambda_0)$, we also have
\begin{eqnarray}\label{eq: F homogeneous}
    \frac{F}{4} = \frac{\Omega}{\pi} = \frac{1}{3\pi}\biggl[\Lambda_0 + \beta_+\Lambda_++ \beta_-\Lambda_-\biggr]\,.
\end{eqnarray}

\textit{Matching the entropy function}---If we substitute the ansatz \eqref{eq: u ansatz} into the summand in \eqref{eq: BA formula} and simplify in the large $N$ limit, the result is
\begin{eqnarray}\label{eq: leading logZ}
&\cZ\equiv\frac{\log Z}{N^\frac{3}{2}}=(b_B-b_C)\Lambda_++(b_B+b_C)\Lambda_-+(1-\fg)\cF_0\nonumber\\
&+m_A\cF_A+m\cF_\mu+m_T\cF_T+o(1)\,,\nonumber\\
&\cF_0\equiv \int dt\rho^2(\theta^2-2\pi\theta+4\mu^2)-\int dt\rho Y\,,\\
&\cF_A\equiv-2(\mu_A-\pi)\int dt\rho^2\theta-\sgn(\mu_A-\pi)\int dt\rho Y\,,\nonumber\\
&\cF_\mu\equiv 2\int dt\rho f_- +8\mu\int dt\rho^2(\theta-\pi)\,,\quad \cF_T\equiv-\int dt \rho\, t\nonumber\,.
\end{eqnarray}
From this expression, it is clear that any dependence on the baryonic fluxes $b_{B,C}$ would disappear on Bethe solutions of the theory with $\U(N)^4$ gauging, which have $\Lambda_\pm=0$. We then use the identities
\begin{eqnarray}\label{eq: logZ pieces as F deriv}
&\pi\cF_0=(\mu_A-\pi)\cF_A+\mu\cF_\mu+\mu_T\cF_T-\Omega-\Lambda_0\nonumber\\
&=-\pi F+(\mu_A-\pi)\cF_A+\mu\cF_\mu+\mu_T\cF_T+\beta_+\Lambda_++\beta_-\Lambda_-\,,\nonumber\\
&\cF_A=-\frac{\partial\Omega}{\partial\mu_A}=\frac{\pi}{2}\frac{\partial F}{\partial\mu_A}\,,\quad \cF_\mu=-\frac{\partial\Omega}{\partial\mu}=\frac{\pi}{2}\frac{\partial F}{\partial\mu}\,,\\
&\cF_T=-\frac{\partial\Omega}{\partial\mu_T}=\frac{\pi}{2}\frac{\partial F}{\partial\mu_T}\,.\nonumber
\end{eqnarray}
The first equality in these identities follow from evaluating the integrals on the solutions \eqref{eq: node 3 4 sol}, \eqref{eq: node 1 2 sol}, where the partial derivatives of $\Omega$ are taken keeping the K\"ahler parameters constant. The second equality follows from \eqref{eq: F normalized} and \eqref{eq: F homogeneous}. Since the right hand side of \eqref{eq: F normalized} is stationary with respect to $(\Lambda_\pm,\Lambda_0)$, only the explicit dependence on mesonic chemical potentials in $\Omega$ contribute to the derivatives. From \eqref{eq: F normalized}, we also need
\be\label{eq: lambda as F deriv}
\Lambda_\pm=\frac{\pi}{4}\left(\frac{\partial F}{\partial\beta_B}\mp\frac{\partial F}{\partial\beta_C}\right)\,.
\ee
Inserting \eqref{eq: logZ pieces as F deriv}, \eqref{eq: lambda as F deriv} into $\cZ$ in \eqref{eq: leading logZ}, and converting derivatives of $F$ with respect to $(\beta_B,\beta_C,\mu_A,\mu,\mu_T)$ into those with respect to $\Delta_a$ using the dictionary \eqref{eq: chem pot lambda dict}, we get
\be
\cZ=(\fg-1)F+\frac{1}{2}\sum_{a=1}^6((1-\fg)\Delta_a-\fn_a)\frac{\partial F}{\partial\Delta_a}+o(1)\,,
\ee
where the fluxes $\fn_a$ are identified as
\begin{eqnarray}
    \fn_1=-b_A-m_A\,,\quad \fn_2=-b_B-m+\frac{m_T}{2k}\,,\nonumber\\
    \fn_3=-b_C+m+\frac{m_T}{2k}\,,\quad \fn_4=-b_B+m-\frac{m_T}{2k}\,,\\
    \fn_5=-b_C-m-\frac{m_T}{2k}\,,\quad \fn_6=-b_A+m_A\,.\nonumber
\end{eqnarray}
Note that these identifications are exactly those implied by \eqref{eq: chem pot lambda dict} \footnote{There is an overall sign because the conventions of \cite{Hosseini:2025mgf} sets $\fn_a = -\frac{1}{2\pi}\int_{\Sigma_\fg}dA_a$. This is evidenced by the topological twist condition, which is $\sum_a\fn_a=2(1-\fg)$ in their conventions.}. By construction, the free energy $F$ is homogeneous of degree $2$, which implies $\sum_a\Delta_a\frac{\partial F}{\partial\Delta_a}=2F$ and
\be
\cZ=-\frac{1}{2}\sum_{a=1}^6\fn_a\frac{\partial F}{\partial \Delta_a} + o(1)\,.
\ee
This is exactly the black hole entropy function constructed in \cite{Hosseini:2025ggq,Hosseini:2025mgf}, whose Legendre transform with respect to $\Delta_a$ gives the Bekenstein-Hawking entropy of static dyonic black holes in $\AdS\times Q^{1,1,1}/\bZ_k$, including those carrying baryonic electric and magnetic charges.

\textit{Discussion}---We have identified a large $N$ Bethe solution of the theory dual to M-theory on $\AdS\times Q^{1,1,1}/\bZ_k$ whose leading contribution to the topologically twisted index reproduces the gravitational entropy function with baryonic chemical potentials and magnetic fluxes. An essential ingredient is the choice of abelian gauging that retains the two baryonic symmetries as global symmetries. The resulting Bethe equations admit additional parameters $L_\pm$, whose large $N$ limits encode the baryonic dependence. We expect that analogous computations will go through for other holographic quiver gauge theories with baryonic symmetries, once the correct gauging is identified.

\begin{acknowledgments}
 We are grateful to Alberto Zaffaroni, Diego Rodriguez-Gomez, and Xuao Zhang for useful discussions. This work is supported by NSFC NO. 12675092, 12175237. 

 Statement regarding the use of AI: The numerical solutions were computed using Python scripts generated with the assistance of ChatGPT (GPT-6), with the authors own code as a starting point. ChatGPT was also used in polishing the figures, but none of the text was written by AI. The ideas for this project are entirely the author's own. 
\end{acknowledgments}

\bibliographystyle{apsrev4-2}
\bibliography{BHEntropy}

\end{document}